\documentclass[amsmath,amssymb,aps,prd,a4paper,onecolumn,notitlepage,superscriptaddress]{revtex4-1}
\usepackage{graphicx}
\usepackage{subfigure}
\usepackage{amsmath}
\usepackage[section]{placeins}
\usepackage{slashed}
\usepackage{color}
\usepackage{soul}
\usepackage{appendix}
\usepackage{placeins}
\usepackage{float}
\usepackage[utf8]{inputenc}
\usepackage{pstricks}
\usepackage{multirow}
\usepackage{longtable}
\usepackage{hyperref}
\usepackage{braket}
\usepackage[normalem]{ulem} 
\usepackage{longtable,booktabs}
\newcommand{\be}{\begin{equation}}
\newcommand{\ee}{\end{equation}}
\newcommand{\ben}{\begin{eqnarray}}
\newcommand{\een}{\end{eqnarray}}

\usepackage{stackengine}

\usepackage{verbatim}
\usepackage{hyperref}
\usepackage{bm}
\usepackage{tikz}
\usetikzlibrary{tikzmark}

\begin{document}

\title{$D^{+}p$ and $D^{-}p$ femtoscopy and implications for the existence of $\bar{D} N$ and $DN$ bound states  }

\author{Yi-bo Shen}
\affiliation{School of Physics,  Beihang University, Beijing 102206, China}

\author{Zhi-Wei Liu}
\affiliation{Institute for Advanced Study in Nuclear Energy \& Safety,
College of Physics and Optoelectronic Engineering,
Shenzhen University, Shenzhen 518060, China}
\affiliation{Shenzhen Key Laboratory of Nuclear and Radiation Safety,
Shenzhen 518060, China}

\author{Jun-Xu Lu}
\affiliation{School of Physics,  Beihang University, Beijing 102206, China}

\author{Ming-Zhu Liu}
\affiliation{Frontiers Science Center for Rare Isotopes, and School of Nuclear Science and Technology, Lanzhou University, Lanzhou 730000, China}

\author{Li-Sheng Geng}\email[Corresponding author: ]{lisheng.geng@buaa.edu.cn}
\affiliation{School of Physics,  Beihang University, Beijing 102206, China}
\affiliation{Sino-French Carbon Neutrality Research Center, \'Ecole Centrale de P\'ekin/School of General Engineering, Beihang University, Beijing 100191, China}
\affiliation{Peng Huanwu Collaborative Center for Research and Education, Beihang University, Beijing 100191, China}
\affiliation{Southern Center for Nuclear-Science Theory (SCNT), Institute of Modern Physics, Chinese Academy of Sciences, Huizhou 516000, China}

\begin{abstract}

Over the past two decades,  many new hadronic states have been discovered experimentally, but their underlying nature remains unclear. Because many such states lie near the thresholds of two conventional hadrons, it is widely acknowledged that understanding hadron-hadron interactions is essential to unraveling their nature. Recent studies have shown that femtoscopy is a powerful tool for studying interactions among unstable hadrons. 
In this work, we derive the $\bar{D}N$ interactions in chiral effective field theory and fit the leading- and next-to-leading-order contact terms to the HAL QCD $\bar DN$ scattering phase shifts, and derive the $DN$ interactions assuming SU(4) flavor symmetry.
We calculate both $D^+p$ and $D^-p$ correlation functions with the so-obtained chiral interactions. The $D^-p$ results are compared with the ALICE femtoscopic data from $pp$ collisions at $\sqrt{s}=13$ TeV and the $D^-p$ correlation function obtained with the HAL QCD $\bar DN$ interaction. The $D^+p$ results are compared with the $D^+p$ correlation function obtained with another chiral $DN$ interaction derived assuming resonance saturation. 
The two chiral interactions have different implications for the possible existence of near-threshold $DN$ and $\bar{D}N$ bound states, highlighting the need to clarify the present situation by further theoretical and experimental studies.

\end{abstract}

\date{\today}

%\date{\today}

\maketitle

\section{Introduction}
A large number of the so-called exotic hadrons, beyond the conventional quark model of $q\bar{q}$ mesons and $qqq$ baryons~\cite{Gell-Mann:1964ewy, Zweig:1964ruk}, have been
discovered in the past two decades~\cite{Briceno:2015rlt,Richard:2016eis,Yuan:2018inv,Belle-II:2018jsg,BESIII:2020nme,Gershon:2022xnn,Liu:2023hhl,Wang:2025dur,Bai:2026atm}, enriching hadron spectroscopy and providing new insights into non-perturbative strong interactions. Studying the strong interactions among unstable hadrons, especially those involving charm quarks~\cite{Chen:2016qju,Hosaka:2016pey,Ge:2026moy, Shen:2024npc,Lebed:2016hpi,Guo:2017jvc,Karliner:2017qhf}, is vital to understand the nature of these exotic hadron states, such as $X(3872)$, $T_{cc}(3875)$, and the $P_c$ states, which are tetraquark or pentaquark candidates. Many methods have been explored to study the interactions between charmed hadrons and nucleons, including the one-boson exchange model~\cite{Tornqvist:1991ks,Haidenbauer:2007jq,Hofmann:2005sw,Liu:2009qhy,Fontoura:2012mz,Yamaguchi:2011xb,He:2010zq,Liu:2019stu}, chiral effective field theory (ChEFT)~\cite{Wang:2020dhf,Meng:2019nzy}, and lattice QCD~\cite{Yamada:2026bfl,Zhang:2025zaa,Murakami:2025owk}. However, these methods sometimes yield contradictory results. 

Recently, femtoscopy,  a technique that analyzes momentum correlations between particles emitted in high-energy collisions,  has emerged as a powerful alternative for probing the strong interaction~\cite{Fabbietti:2020bfg,Liu:2024uxn,Liu:2025rci}. By measuring momentum correlation functions (CFs), femtoscopy offers valuable insights into hadron-hadron interactions, enabling the discrimination between strongly attractive, weakly attractive, and repulsive hadron-hadron forces~\cite{Liu:2023uly,Liu:2023wfo}. 
Moreover, femtoscopy can help discriminate among bound, virtual, and resonant states near mass thresholds corresponding to different strengths of the underlying hadron-hadron interaction~\cite{Liu:2024nac,Liu:2025wwx,Liu:2025nze}, offering significant potential to probe the nature of exotic states~\cite{Liu:2024uxn}..  Furthermore, momentum CFs can be employed to investigate cusp effects arising from coupled-channel interactions~\cite{Kamiya:2019uiw,Liu:2022nec,Xie:2025xew}, to probe the dressing of bare states and identify their existence~\cite {Shen:2025qpj}, and to study three-hadron interactions~\cite{Kievsky:2023maf, ALICE:2025aur}. In a recent work,  it was pointed out that the interference between the incident and scattered waves is responsible for the shift of the $\Delta(1232)$ peak in the $\pi^{+}p$ CF~\cite{Liu:2026vkc}. 

In the past years, the ALICE Collaboration has studied various hadron-hadron interactions using femtoscopy~\cite{ALICE:2019eol,ALICE:2019buq,ALICE:2021njx,ALICE:2018ysd,ALICE:2021cpv,ALICE:2019gcn,ALICE:2020wvi,ALICE:2022yyh,ALICE:2023wjz,ALICE:2025flv,ALICE:2021ovd}. More recently, they have achieved breakthroughs in femtoscopic measurements with charmed hadrons, opening a new and promising avenue for experimental exploration in the charm sector~\cite{ALICE:2024bhk,Zhang:2025szg}. More specifically, 
two-particle momentum correlations of $pD^{-}$ and $\bar{p}D^+$ pairs have been measured in
high-multiplicity pp collisions at $\sqrt{s}=13$ TeV~\cite{ALICE:2022enj}. In Ref.~\cite{Barbat:2025orm}, the authors computed the corresponding CFs using the one-boson-exchange potential and zero-range
approximations. They emphasized the importance of coupled channels and off-shell effects. However, their $D^{-}p$ results do not agree with the experimental data~\cite{ALICE:2022enj}.

In this work, we construct two chiral interactions using the HAL QCD $\bar DN$ scattering input and assuming SU(4) symmetry and calculate both $D^-p$ and $D^+p$ CFs with the so-obtained interactions.  We also employ the chiral $DN$ interaction of Ref.~\cite{Wang:2020dhf} to calculate the $D^+p$ CFs and the HAL QCD $\bar DN$ interaction of Ref.~\cite{Yamada:2026bfl} to calculate the $D^-p$ CFs. For the HAL QCD $D^-p$ calculation, we examine the effect of the coupling to the $\bar D^0n$ channel. Sec. II presents the formalism and the resulting interactions. The numerical results are discussed in Sec. III and summarized in Sec. IV.

\section{Theoretical Formalism}
In this section, we present the formalism for calculating the CFs. We then describe the construction of the $\bar{D}N$ and $DN$ interactions in ChEFT and the HAL QCD potential used for the $D^-p$ calculation.
\subsection{Femtoscopic correlation functions}

In the present work, the $D(\bar{D})N$ CFs are computed following the Koonin-Pratt formalism~\cite{Koonin:1977fh,Pratt:1990zq}:
\begin{align}\label{Eq:K-P_function}
    C(k) = \int S(\mathbf{r})|\psi_k(\mathbf{r})|^2\mathrm{d}^3r,
\end{align}
where $k=|\mathbf{p}_1-\mathbf{p}_2|/2$ is the reduced relative momentum of $D(\bar{D})N$ in the center-of-mass frame, $\mathbf{r}$ is the relative distance between the $D(\bar{D})N$ pair, $S(\mathbf{r})$ is the source function, and $\psi_k(\mathbf{r})$ is the $D(\bar{D})N$ scattering wave function. In this work, as is commonly done, we choose a normalized Gaussian distribution for the source function, which only depends on $r$
\begin{align}\label{Eq:Gaussian_source}
    S_G(r)=\frac{1}{(4\pi r_0^2)^{\frac{3}{2}}}\mathrm{exp}\,(-\frac{r^2}{4r_0^2}),
\end{align}
where $r_0$ is the source size parameter. The scattering wave function is obtained by solving the Schr\"odinger equation in configuration space, which reads
\begin{align}\label{Eq:SE}
    -\frac{\hbar^2}{2\mu}\frac{\mathrm{d}^2u_l(r)}{\mathrm{d}r^2}+\left[\frac{\hbar^2}{2\mu}\frac{l(l+1)}{r^2}+V(r)\right]u_l(r)=Eu_l(r),
\end{align}
where $\mu=m_1 m_2 /\left(m_1+m_2\right)$ is the reduced mass of the system, and $E=\hbar^2 k^2 / 2 \mu$ is the total energy. We specify the potential $V(r)$ for the $D^+p$ and $D^-p$ systems of interest below. 

The CF, averaged over spin, is
\begin{align}\label{Eq:CATS_CF}
    C_{\rm tot}(k)=\sum_{S,L,J}c_{S,L,J} C_{S,L,J}(k),
\end{align}
where each $C_{S,L,J}(k)$ is evaluated via the Koonin-Pratt equation, $c_{S,L,J}=\frac{(2S+1)}{(2s_1+1)(2s_2+1)}\frac{(2J+1)}{(2L+1)(2S+1)}$ is the weight of each $\{S,L,J\}$ channel~\cite{Mihaylov:2018rva}, and  $s_1$, $s_2$ denote the spins of the pair, respectively.

The above formalism can be easily extended to coupled channels. The corresponding CF for the $ith$ channel of a coupled-channel system is~\cite{Liu:2026esv}:
\begin{equation}
\begin{aligned}
C_i(k)
&=1+\sum_{S,L,J}c_{(S,L,J)}\sum_{j=1}^{N}\,(2L_j+1)
\int_0^{\infty}\!4\pi r^2\mathrm{d}r\,S(r)
\Big[\omega_j\big|R^{ij}_{S,L,J}(k_j,r)\big|^2-\delta_{ij}\big|j_{L_j}(k_jr)\big|^2\Big],
\label{cfcoupled}
\end{aligned}
\end{equation}
where $\omega_j$ is the weight for each component of the multi-channel wave function, $j_{L_{j}}\left(k_j r\right)$ is the spherical Bessel function, and $R_{S,L,J}^{i j}(k_jr)=u_{i}^{j}(r)/(k_jr)$ is the radial scattering wave function, which can be obtained by solving the following coupled-channel  Schr\"odinger equation.
\begin{equation}
\left[-\frac{\hbar^2}{2 \mu_j} \frac{d^2}{d r^2}+\frac{\hbar^2l_j\left(l_j+1\right)}{2 \mu_j r^2}+W_j\right] u_i^j(r)+\sum_k V_{j k}(r) u_i^k(r)=E u_i^j(r),
\label{eq3}
\end{equation}
where $W_j$ is the threshold mass difference between the $j$th channel and the reference channel. 

\subsection{$D(\bar{D})N$ interactions in ChEFT}

In this subsection, we start from the $DN$ potential of Ref.~\cite{Wang:2020dhf} to construct the $\bar{D}N$ interaction. We use charge conjugation to obtain the pion vertices for anticharmed mesons. The phase factors cancel in two-pion exchanges. Thus, in the isospin limit, the two-pion-exchange potentials are the same for equal meson masses and axial couplings. For the contact terms, we assume SU(4) flavor symmetry and use the same low-energy constants in both systems.

Ref.~\cite{Wang:2020dhf} derived the $D N$ interactions in ChEFT up to next-to-leading order, including contact and two-pion exchange contributions. The two leading-order low-energy constants (LECs), $D_a$ and $E_a$, were estimated by relating them to the $N \bar{N}$ interaction via a quark-level Lagrangian inspired by the resonance saturation mechanism. The two-pion exchanges receive contributions from eight Feynman diagrams, as shown in Fig.~2 of Ref.~\cite{Wang:2020dhf}. Since the NLO LECs can not be determined, their contributions were ignored~\cite{Wang:2020dhf}. The resulting potential reads 
\begin{equation}
V_{ChEFT} = V^{CT} + V^{TPE}.
\end{equation}
The two terms describe the contact interaction (CT) and two-pion exchange (TPE) contributions, respectively. Parity forbids the coupling of
one pion to two pseudoscalar heavy mesons, so the one-pion-exchange potential vanishes.

\textit{Contact interaction.}
Chiral perturbation theory can describe the $\bar{D}N$ interaction similarly. The contact contributions have the same form as those of the $DN$ system, according to the leading-order  Lagrangian describing the interaction between one nucleon and one charmed meson:
\begin{equation}
\begin{aligned}
& \mathcal{L}_{N H_X}^{(0)}=D_a \bar{N} N\left\langle\bar{H}_X H_X\right\rangle+D_b \bar{N} \gamma_\mu \gamma_5 N\left\langle\bar{H}_X \gamma^\mu \gamma_5 H_X\right\rangle \\
& +E_a \bar{N} \tau_i N\left\langle\bar{H}_X \tau_i H_X\right\rangle+E_b \bar{N} \gamma_\mu \gamma_5 \tau_i N\left\langle\bar{H}_X \gamma^\mu \gamma_5 \tau_i H_X\right\rangle,
\end{aligned}
\end{equation}
where $\mathcal{N}=(p, n)^T$ and $X$ denotes either the charmed meson $D$ or the anticharmed meson $\bar{D}$. For charmed mesons, the heavy-meson field is written as $H_D=\frac{1+\not v}{2}\left(P_D^{* \mu} \gamma_\mu+i P_D \gamma_5\right)$,
with $P_D=\left(D^0, D^{+}\right)^T$ and $P_D^*=\left(D^{* 0}, D^{*+}\right)^T$. 
The corresponding anticharmed field is obtained by charge conjugation and contains 
$P_{\bar{D}}=\left(\bar{D}^0, D^{-}\right)^T$ and $P_{\bar{D}}^*=\left(\bar{D}^{* 0}, D^{*-}\right)^T$.  For the LO and NLO contact terms, the corresponding potential reads,
\begin{equation}
\mathcal{V}_{D N}^{X_{1}}=D_a-4 E_a\left(\mathbf{I}_1 \cdot \mathbf{I}_2\right),
\label{leading order}
\end{equation}
 \begin{equation}
V_{X N}^{(2)}=C_1^{(X)} q^2+C_2^{(X)} k^2+C_5^{(X)} i \mathbf{S}\cdot(\mathbf{q} \times \mathbf{k}).
\end{equation}
 Here, $X$ denotes the contact term, $I_1$ and $I_2$ represent the isospin of $D$ and $N$, and $q$ is the transfer momentum. $\boldsymbol{k}=\left(\boldsymbol{p}_N+\boldsymbol{p}_D\right) / 2$ is the average momentum, and $S$ is the total spin. Projected to $S$-wave, the contribution of the $C_5$ term vanishes.
 For the contact interaction, the $D N$ and $\bar{D} N$ systems, in principle, involve independent LECs, denoted by $\left(D_a, E_a\right)$ and $\left(\bar{D}_a, \bar{E}_a\right)$, respectively. In the present work, we assume $SU(4)$ symmetry on the contact interaction, i.e., $D_a^{(\bar{D})}=D_a^{(D)}$, $E_a^{(\bar{D})}=E_a^{(D)} $.  Following the same $SU(4)$-symmetric assumption, we identify the NLO low-energy constants of the two systems, $C_1^{(\bar{D})}=C_1^{(D)}$, $C_2^{(\bar{D})}=C_2^{(D)}$, and $C_5^{(\bar{D})}=C_5^{(D)}$.

\textit{Two-pion exchanges.} 
The TPE potential for the $DN$ system in Ref.~\cite{Wang:2020dhf} consists of one
football diagram, three triangle diagrams, two box diagrams, and two crossed-box diagrams, which reads
\begin{equation}
V^{TPE}=\mathcal{V}_{D N}^{F_{1}}+\mathcal{V}_{D N}^{T_{1}}+\mathcal{V}_{D N}^{T_{2}}+\mathcal{V}_{D N}^{T_{3}}+\mathcal{V}_{D N}^{B_{1}}+\mathcal{V}_{D N}^{B_{2}}+\mathcal{V}_{D N}^{R_{1}}+\mathcal{V}_{D N}^{R_{2}},
\end{equation}
where
\begin{equation}
\mathcal{V}_{D N}^{F_{1}}=\left(\mathbf{I}_1 \cdot \mathbf{I}_2\right) \frac{1}{f_\pi^4} J_{22}^F\left(m_\pi, q\right),
\end{equation}
\begin{equation}
\begin{aligned}
\mathcal{V}_{D N}^{T_{1}}= & \left(\mathbf{I}_1 \cdot \mathbf{I}_2\right) \frac{g^2}{f_\pi^4}\left[(d-1) J_{34}^T\right. \\
& \left.-\boldsymbol{q}^2\left(J_{24}^T+J_{33}^T\right)\right]\left(m_\pi, \mathcal{E}-\delta_b, q\right),
\end{aligned}
\end{equation}
\begin{equation}
\begin{aligned}
\mathcal{V}_{D N}^{T_{2}}= & \left(\mathbf{I}_1 \cdot \mathbf{I}_2\right) \frac{4 g_\delta^2}{3 f_\pi^4}\left[(2-d) J_{34}^T\right. \\
& \left.-\boldsymbol{q}^2 \frac{2-d}{d-1}\left(J_{24}^T+J_{33}^T\right)\right]\left(m_\pi, \mathcal{E}-\delta_a, q\right),
\end{aligned}
\end{equation}
\begin{equation}
\mathcal{V}_{D N}^{T_{3}}=\left(\mathbf{I}_1 \cdot \mathbf{I}_2\right) \frac{g_a^2}{f_\pi^4}\left[(d-1) J_{34}^T-\boldsymbol{q}^2\left(J_{24}^T+J_{33}^T\right)\right]\left(m_\pi, \mathcal{E}, q\right),
\end{equation}
\begin{equation}
\begin{aligned}
\mathcal{V}_{D N}^{B_{1}}= & {\left[\frac{1}{8}-\frac{1}{3} \mathbf{I}_1 \cdot \mathbf{I}_2\right] \frac{3 g^2 g_a^2}{2 f_\pi^4}\left[\boldsymbol{q}^4\left(J_{22}^B+2 J_{32}^B+J_{43}^B\right)\right.} \\
& +\left(d^2-1\right) J_{41}^B-2 \boldsymbol{q}^2(d+1)\left(J_{31}^B+J_{42}^B\right) \\
& \left.-\boldsymbol{q}^2 J_{21}^B\right]\left(m_\pi, \mathcal{E}, \mathcal{E}-\delta_b, q\right),
\end{aligned}
\end{equation}
\begin{equation}
\begin{aligned}
\mathcal{V}_{D N}^{B_{2}}= & {\left[\frac{1}{2}+\frac{2}{3} \mathbf{I}_1 \cdot \mathbf{I}_2\right] \frac{g^2 g_\delta^2}{f_\pi^4}\left[\boldsymbol{q}^4 \frac{d-2}{d-1}\left(J_{22}^B+2 J_{32}^B+J_{43}^B\right)\right.} \\
& +\left(d^2-d-2\right) J_{41}^B-2 \boldsymbol{q}^2 \frac{d^2-d-2}{d-1}\left(J_{31}^B+J_{42}^B\right) \\
& \left.-\boldsymbol{q}^2 \frac{d-2}{d-1} J_{21}^B\right]\left(m_\pi, \mathcal{E}-\delta_a, \mathcal{E}-\delta_b, q\right),
\end{aligned}
\end{equation}
\begin{equation}
\mathcal{V}_{D N}^{R_{ i}}=\left.\mathcal{V}_{D N}^{B_{ i}}\right|_{J_{i j}^B \rightarrow J_{i j}^R, \mathbf{I}_1 \cdot \mathbf{I}_2 \rightarrow-\mathbf{I}_1 \cdot \mathbf{I}_2}.
\end{equation}
Here $J_{i j}^X\left(m_\pi, \Delta, q\right)(X=F, T, B, R)$ can be found in Ref.~\cite{Wang:2018atz}, where the superscripts label the type of Feynman diagrams:  $F$ denotes the football diagram, $T$ denotes the triangle diagram, $B$ denotes the box diagram, and $R$ denotes the crossed box diagram. The subscripts distinguish different diagrams of the same topology, e.g., $T_{1}$, $T_{2}$, and $T_{3}$ correspond to three distinct triangle diagrams in the $DN$ system.  The pion decay constant is $f_\pi=92.4$ MeV, and the axial couplings for the nucleon and the charmed meson are $g_a \simeq 1.29$ and $g \simeq-0.59$, respectively. $m_\pi$ is the pion mass. The mass splittings $\delta_b=m_{D^*}-m_D$ and $\delta_a=m_{\Delta}-m_N$ appear in the two-pion exchange loop integrals, with the $\Delta(1232)$ explicitly included as an intermediate state. The dimensional regularization parameter $d$ is set to 4 and the residual energy $\mathcal{E}$ is taken to be zero in the numerical study.

To derive the pion vertices for charmed and anticharmed mesons, we use the LO covariant chiral Lagrangian of Ref.~\cite{Altenbuchinger:2013vwa} describing the interactions between the Nambu-Goldstone bosons and the
heavy-light pseudoscalar and vector mesons, which reads,
\begin{equation}
\begin{aligned}
\mathcal{L}^{(1)}= & \left\langle\mathcal{D}_\mu P \mathcal{D}^\mu P^{\dagger}\right\rangle-m_P^2\left\langle P P^{\dagger}\right\rangle-\left\langle\mathcal{D}_\mu P^{* \nu} \mathcal{D}^\mu P_\nu^{* \dagger}\right\rangle+m_{P^*}^2\left\langle P^{* \nu} P_\nu^{* \dagger}\right\rangle \\
& +i \tilde{g}_{P P^* \phi}\left\langle P_\mu^* u^\mu P^{\dagger}-P u^\mu P_\mu^{* \dagger}\right\rangle+\frac{g_{P^* P^* \phi}}{2}\left\langle\left(P_\mu^* u_\alpha \partial_\beta P_\nu^{* \dagger}-\partial_\beta P_\mu^* u_\alpha P_\nu^{* \dagger}\right) \epsilon^{\mu \nu \alpha \beta}\right\rangle,
\label{LG2}
\end{aligned}
\end{equation}
where $P$ and $P_\mu^*$ represent the triplets of heavy-light pseudoscalar mesons ($D^0, D^{+}, D_s^{+}$) and vector mesons ($D^{* 0}, D^{*+}, D_s^{*+}$ ), respectively. $\mathcal{D}_\mu$ is the chiral covariant derivative defined as $\mathcal{D}_\mu P=\partial_\mu P-\Gamma_\mu P$, where $\Gamma_\mu= \frac{1}{2}\left(\xi^{\dagger} \partial_\mu \xi+\xi \partial_\mu \xi^{\dagger}\right)$ is the vector current. $u_\mu=i\left(\xi^{\dagger} \partial_\mu \xi-\xi \partial_\mu \xi^{\dagger}\right)$ is the axial-vector current, and $\xi$ satisfies $\xi^2=\exp \left(i \Phi / f_0\right)$ with $\Phi$ the octet matrix of NGBs and $f_0$ being the NGB decay constant in the chiral limit. The quantities $m_P$ and $m_{P^*}$ are the masses of $P$ and $P^*$ in the chiral limit. $\tilde{g}_{P P^* \phi}$ (with mass dimension 1) and $g_{P^* P^* \phi}$ (dimensionless) are coupling constants. $\epsilon^{\mu \nu \alpha \beta}$ is the fully antisymmetric Levi-Civita tensor, which appears in the term that couples vector mesons to the axial current. Expanding Eq.~\eqref{LG2}, one obtains the vertices relevant for the two-pion-exchange contribution as
\begin{equation}
\Gamma_\mu=
\frac{1}{8f_0^2}[\Phi,\partial_\mu\Phi]
+\mathcal O(\Phi^4),
\qquad
u_\mu=
-\frac{1}{f_0}\partial_\mu\Phi
+\mathcal O(\Phi^3).
\end{equation}
The corresponding vertices are
\begin{align}
V_{D^*D\pi}^{a,\mu}
&=
\frac{\widetilde g_{PP^*\phi}}{f_0}\,q^\mu T^a,\\
V_{D^*D^*\pi}^{a,\mu\nu}
&=
\frac{g_{P^*P^*\phi}}{2f_0}
\epsilon^{\mu\nu\alpha\beta}
q_\alpha(p+p')_\beta T^a,\\
V_{DD\pi\pi}^{ab}
&=
\frac{(p+p')\cdot(k_1-k_2)}{8f_0^2}
[T^a,T^b],
\end{align}
where $p$ and $p'$ are the initial and final heavy-meson momenta, $q=p'-p$ is the pion momentum, and $k_1$ and $k_2$ are the momenta of the two pions. The matrix $T^a$ is the isospin transformation matrix. For anticharmed mesons, the vertices have the same
momentum and coupling structures,
\begin{align}
V_{\bar D^*\bar D\pi}^{a,\mu}
&=
\eta\,
\frac{\widetilde g_{PP^*\phi}}{f_0}\,q^\mu T^a,\\
V_{\bar D^*\bar D^*\pi}^{a,\mu\nu}
&=
\eta\,
\frac{g_{P^*P^*\phi}}{2f_0}
\epsilon^{\mu\nu\alpha\beta}
q_\alpha(p+p')_\beta T^a,\\
V_{\bar D\bar D\pi\pi}^{ab}
&=
\frac{(p+p')\cdot(k_1-k_2)}{8f_0^2}
[T^a,T^b],
\end{align}
where $\eta=\pm1$ is a convention-dependent phase of the
charge-conjugate heavy-meson fields. On the heavy-meson line, the two pions couple through either two single-pion vertices or one two-pion vertex. In the first case, the two phase factors give $\eta^2=1$. In the second case, the two-pion vertex has the same form for $D$ and $\bar{D}$ in the isospin basis. Therefore, assuming isospin symmetry and equal $D$--$\bar D$ masses and axial couplings, the strong TPE potentials are identical in the isospin basis:
\begin{equation}
V_{\bar DN}^{\mathrm{TPE}}(q;I)
=
V_{DN}^{\mathrm{TPE}}(q;I),
\qquad I=0,1.
\end{equation}
Therefore, at the order we are working at, the resulting TPE potentials for the $D N$ and $\bar{D} N$ systems are the same. From the above analysis, we conclude that this equivalence also holds for the leading-order and next-to-leading-order contact interactions assuming $SU(4)$ symmetry. In contrast, possible corrections beyond the present single-channel and $SU(4)$-symmetric treatment, including channel-dependent $D^* N$ dynamics and heavier-resonance contributions, are left for future work.

\subsection{$\bar{D}N$ interactions from Lattice QCD simulations}

Recently, the HAL QCD Collaboration derived the $ \bar{D}N$ $S$-wave interactions at the physical point~\cite{Yamada:2026bfl}. The authors employed two fitting forms to parameterize the leading-order $\bar{D} N$ potential extracted from lattice QCD: a three-Gaussian form supplemented with a two-pion exchange term (3G+TPE), motivated by the fact that one-pion exchange is forbidden by parity conservation, for scenario I, and a purely phenomenological four-Gaussian $(4 \mathrm{G})$ form for scenario II. Both fits describe the repulsive core and intermediate-range attractive pocket consistently within statistical uncertainties. In this work, we adopt the potential form of scenario I, which reads:
\begin{equation}
V_{\mathrm{fit}}^{3 \mathrm{G}+\mathrm{TPE}}(r)=c_1 e^{-\left(r / d_1\right)^2}+c_2 e^{-\left(r / d_2\right)^2}+c_3 e^{-\left(r / d_3\right)^2}+c_{\mathrm{TPE}}\left(1-e^{-\Lambda^2 r^2}\right)^2 \frac{e^{-2 m_\pi r}}{r^2}.
\label{lattice}
\end{equation}
In this parameterization, $c_1, c_2, c_3$ and $d_1, d_2, d_3$ denote the strengths and ranges of the Gaussian functions, respectively, with $d_1<d_2<d_3$ describing the short- to medium-distance behavior. The last term accounts for the two-pion exchange contribution: $c_{\text {TPE }}$ is its strength coefficient, $\Lambda$ is a regulator parameter that smoothly suppresses the term at short distances via $\left(1-e^{-\Lambda^2 r^2}\right)^2$, and the factor $e^{-2 m_\pi r} / r^2$ represents the long-range correction of the TPE potential. The specific values of the parameters obtained in Ref.~\cite{Yamada:2026bfl} are reproduced in Table~\ref{CDDbs}.

\begin{table}[!h]
\setlength{\tabcolsep}{7.5pt}
\centering
\caption{Values of the parameters of Eq.~\eqref{lattice} obtained in Ref.~\cite{Yamada:2026bfl}. 
\label{CDDbs}}
\begin{tabular}{cccccccccc}
  \hline\hline
   Isospin  & $c_1$ (MeV) &$c_2$ (MeV)& $c_3$ (MeV) & $c_{TPE}$ (MeV$\cdot$fm$^{2}$) & $d_1$ (fm)  &$d_2$ (fm) &$d_3$ (fm)&$\Lambda$ (MeV)&$m_{\pi}$ (MeV)\\
  \hline
   0 &  $369.44$ & $55.19$ & $219.28$ & $-54.30$ & $0.11$ &$0.23$ &$0.52$ &$562.14$ &137\\
    \hline
   1 &  $715.31$ & $274.33$ & $190.79$ & $-33.71$ & $0.13$ &$0.27$ &$0.56$ &$522.46$ &137\\
 \hline \hline
\end{tabular}
\end{table}

%%%%%%%%%%%%%%%%%%%%%%%%%%%%%%%%%
\section{Results and discussions}
\begin{figure}
\includegraphics[width=0.6\textwidth]{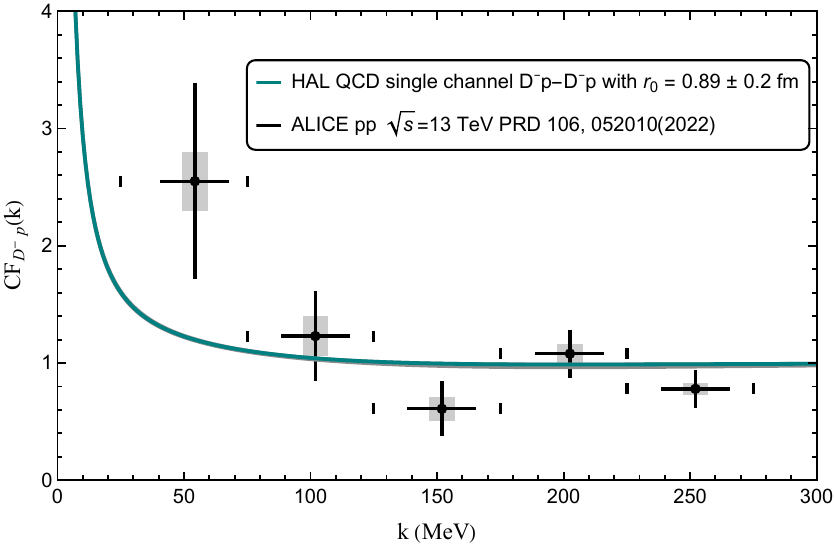} 
\caption{Source-radius dependence of the $D^-p$ CF calculated with the single-channel HAL QCD interaction. The curves correspond to $r_0=0.89\pm0.20~\mathrm{fm}$.}
\label{wucha}
\end{figure}

%%%%%%%%%%%%%%%%%%%%%%%%%%%%%%%%%
We first examine the source-radius dependence of the $D^-p$ CFs using the single-channel HAL QCD interaction.  Following the experimental study~\cite{ALICE:2022enj}, we take a source radius $r_0=0.89$ fm in this work. 
To assess the sensitivity of the CFs to the source radius, we use the HAL QCD interaction as a representative input and vary $r_0$ around its central value of $0.89~\mathrm{fm}$ by $\pm 0.20~\mathrm{fm}$. The resulting $D^-p$ CFs are shown in Fig.~\ref{wucha}. The curves corresponding to different source radii are nearly indistinguishable. The Coulomb attraction dominates the low-momentum enhancement. Its dependence on $r_0$ is weak because the $D^-p$ Bohr radius is much larger than the source size. This indicates that the uncertainty in the source radius has only a negligible impact on the CFs within the range explored here.

\begin{figure}[htbp]
\centering
\includegraphics[width=1\linewidth]{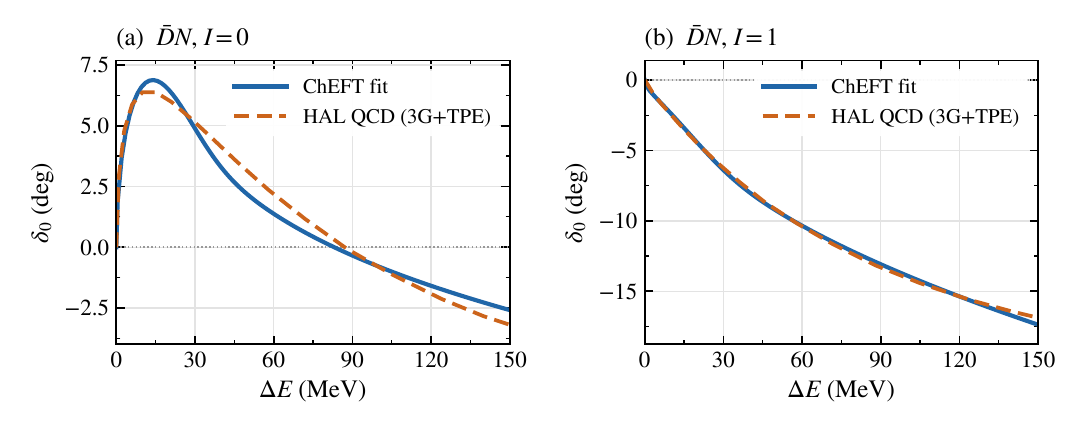}
\caption{ChEFT fits to the HAL QCD S-wave $\bar DN$ phase shifts in the $I=0$ (left) and $I=1$ (right) channels. The orange dashed curves show the central $3\mathrm{G}+\mathrm{TPE}$ results of Ref.~\cite{Yamada:2026bfl}.}
\label{phase}
\end{figure}

To determine the low-energy constants (LECs) of the chiral interaction, we perform a simultaneous fit to the $S$-wave $\bar{D} N$ phase shifts and scattering lengths in the $I=0$ and $I=1$ channels. The phase-shift input was obtained from the central values of the $3 G+$ TPE curves of Ref.~\cite{Yamada:2026bfl}, and the fit was performed for $0<$ $\Delta E \leq 140$ MeV. The $E=0$ point was imposed as the threshold condition $\delta_0(0)=0$ and was not included as an independent fitting point. The NLO contact interaction was treated in the off-shell form
\begin{equation}
V_{\mathrm{CT}}^{(I)}\left(\mathbf{p}^{\prime}, \mathbf{p}\right)=C_{0, I}+C_{1, I} q^2+C_{2, I} k^2,
\end{equation}
where $q=\mathbf{p}^{\prime}-\mathbf{p}$ and $k=\left(\mathbf{p}^{\prime}+\mathbf{p}\right) / 2$. The two isospin channels were fitted independently, giving three parameters for each channel. The fitted $C_{0,0}$ and $C_{0,1}$ are expressed in terms of the isospin-independent LECs $D_a$ and $E_a$ through $C_{0,0}=D_a+3E_a$ and $C_{0,1}=D_a-E_a$. The fitting results are shown in Fig.~\ref{phase}. The fitted LECs are summarized in Table~\ref{FITS}. Using these LECs, we obtained $a^{I=0}=0.26$ fm and $a^{I=1}=-0.05$ fm.

\begin{table}[!h]
\setlength{\tabcolsep}{7.5pt}
\centering
\caption{Values of the LECs obtained by fitting the HAL QCD phase-shift data. 
\label{FITS}}
\begin{tabular}{ccccc}
  \hline\hline
   Isospin  & $D_a$ (GeV$^{-2}$) &$E_a$ (GeV$^{-2}$)& $C_1$ (GeV$^{-4}$) & $C_2$ (GeV$^{-4}$)\\
  \hline
   0 &  $18.41$ & $-10.15$ & $106.57$ & $66.64$ \\
    \hline
   1 &  $18.41$ & $-10.15$ & $106.04$ & $230.32$ \\
 \hline \hline
\end{tabular}
\end{table}

\begin{figure}[htbp]
\centering
\includegraphics[width=0.48\linewidth]{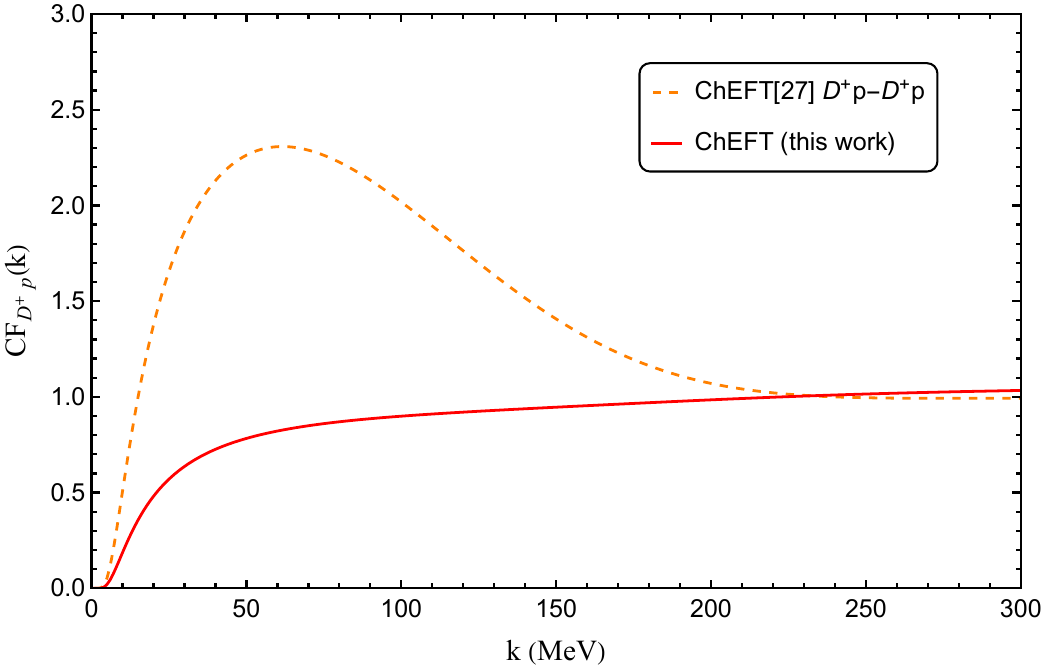}
\hfill
\includegraphics[width=0.48\linewidth]{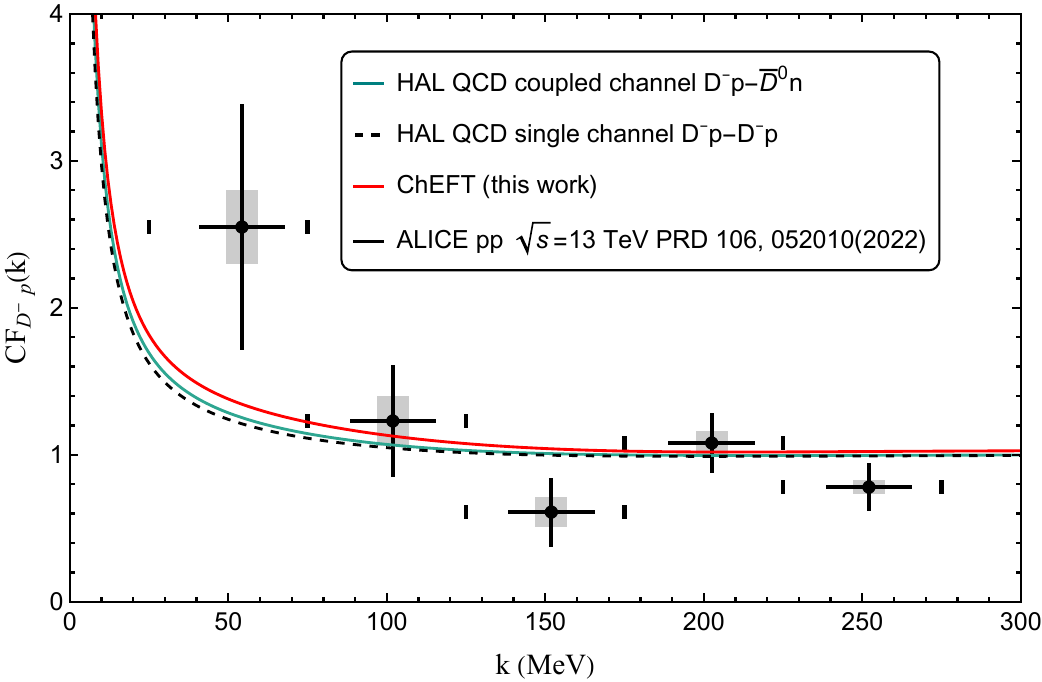}
\caption{CFs for $D^+p$ (left) and $D^-p$ (right) at $r_0=0.89$ fm. The orange dashed curve is obtained with the $DN$ interaction of Ref.~\cite{Wang:2020dhf}. The green solid and black dashed curves show the coupled- and single-channel $D^-p$ results obtained with the HAL QCD $\bar {D}N$ potential, respectively. The red solid curves show the single-channel results obtained with the local approximation to the ChEFT interaction fitted to the HAL QCD $\bar DN$ phase shifts. The $D^-p$ data are taken from ALICE~\cite{ALICE:2022enj}.}
\label{fig:Dpm}
\end{figure}

We first calculate the $D^+p$ CF using the $I=1$ $DN$ interaction of Ref.~\cite{Wang:2020dhf}, with a cutoff of $0.4$ GeV. The results are shown in the left panel of Fig.~\ref{fig:Dpm}.  The Coulomb repulsion suppresses both curves at the lowest momenta. The $D^+p$ CF calculated with the interaction of Ref.~\cite{Wang:2020dhf} exhibits a pronounced peak, while those calculated with our interaction rise more gradually toward unity. In Ref.~\cite{Wang:2020dhf}, the authors estimated the contact LECs from the $\bar NN$ interaction through a quark-level matching procedure. They then calculated the binding energies of the $DN$ and $D^{*}N$ systems. For the $DN$ channel with $J=1/2$, they obtained $\Delta E=-11.1$ MeV. For the $D^{*}N$ channels with $J=1/2$ and $J=3/2$, they obtained $-1.5$ and $-6.7$ MeV, respectively. The corresponding masses were $2792.0$, $2943.6$, and $2938.4$ MeV. The two $D^{*}N$ masses were close to the measured mass of $\Lambda_c(2940)$. The authors therefore proposed that $\Lambda_c(2940)$ could be a $D^{*}N$ molecule. However, the determination of the LECs from the $\bar NN$ interaction involves considerable uncertainties. Ref.~\cite{Wang:2020dhf} considered two sets of $\bar NN$ inputs with cutoff combinations $(\Lambda,\widetilde{\Lambda})=(450,500)$ and $(650,700)$ MeV. The corresponding quark-level couplings were $(c_s,c_t)=(-8.1,0.65)$ and $(-11.1,4.5)$ GeV$^{-2}$, respectively. The value of $c_s$ changed moderately, while $c_t$ changed significantly. Using the second set and a $D^{(*)}N$ potential cutoff of $0.6$ GeV, the authors obtained much deeper bound states. The energy shifts were $-142.3$ MeV for the $DN$, $J=1/2$ channel and $-294.8$ MeV for the $D^{*}N$, $J=1/2$ channel. They regarded these states as unnaturally deep within their framework. They therefore used the first set for their main predictions.
Ref.~\cite{Wang:2020dhf} also studied the contribution of the $\Delta(1232)$ intermediate state to the two-pion-exchange interaction. In the $D^{*}N$, $J=3/2$ channel, omitting the $\Delta$ changed the energy shift from $-6.7$ to approximately $-16$ MeV. This result shows that the treatment of intermediate resonances also affects the predicted binding energies. Together, these results indicate substantial uncertainties in the interaction. Further constraints on the contact LECs from lattice QCD and experimental measurements are therefore needed.

Next, we compute the CFs for $D^{-}p$ with Eq.~\eqref{lattice}. We show the results as green solid and black dashed lines in Fig.~\ref{fig:Dpm}. For the coupled-channel case, we set $\omega_j=1$ in Eq.~\eqref {cfcoupled}. The coupled-channel potential for the $D^{-} p$ and $\bar{D}^0 n$ system is derived from the $\bar{D}N$ interactions in the $I=0$ and $I=1$ channels. Assuming isospin symmetry, the physical two-body states $\left|D^{-} p\right\rangle$ and $\left|\bar{D}^0 n\right\rangle$ are expressed as linear combinations of the isoscalar and isovector states via the appropriate Clebsch-Gordan coefficients. Consequently, the diagonal and off-diagonal potential matrix elements are obtained as 1/2($V_{\bar{D} N}^{I=1} + V_{\bar{D} N}^{I=0}$) and 1/2($V_{\bar{D} N}^{I=1} - V_{\bar{D} N}^{I=0}$), with coefficients fixed by the isospin decomposition. The Coulomb interactions in the $D^-p$ channel also modify them. We observe that the net $D^{+}p$ interaction is repulsive, whereas the $D^{-}p$ interaction is attractive. The red solid curve in the right panel of Fig.~\ref{fig:Dpm} is obtained from our chiral interaction in the single-channel approximation. The strong potential is the average of its $I=0$ and $I=1$ components. The HAL QCD and ChEFT results show similar momentum dependence, with an enhancement at low relative momenta. The ChEFT curve lies slightly above the two HAL QCD curves in the low-momentum region. At the lowest measured momentum, all three predictions lie below the central value reported by ALICE. The present data uncertainties limit the discrimination between these descriptions of the $\bar {D}N$ interaction. Furthermore, the HAL QCD analysis finds no bound state in either isospin channel, with a positive but small scattering length for isospin zero, $a_0^{I=0}=0.321 \pm 0.116$ fm, and a negative scattering length for isospin 1, $a_0^{I=1}=-0.052 \pm 0.071$ fm for the $\bar{D}N$ system. In their convention, a negative scattering length corresponds to a repulsive interaction or an attractive potential capable of generating a bound state. In contrast, a positive scattering length indicates an attractive interaction that is not strong enough to produce a bound state. For comparison, we calculate the corresponding scattering length with the chiral potential of Ref.~\cite{Wang:2020dhf}. The results are  $a_0^{I=0}=-2.46$ fm and  $a_0^{I=1}=1.39$ fm. These results are consistent with the conclusion in Ref.~\cite{Wang:2020dhf}, which finds a bound state in the $DN(I=0)$ channel but not in the $DN(I=1)$ channel. Our ChEFT interaction fitted to the HAL QCD phase shifts is weakly attractive in the $I=0$ channel and repulsive in the $I=1$ channel. In contrast, the interaction of Ref.~\cite{Wang:2020dhf} is strongly attractive in the $I=0$ channel and weakly attractive in the $I=1$ channel.

\begin{figure}
\includegraphics[width=0.6\textwidth]{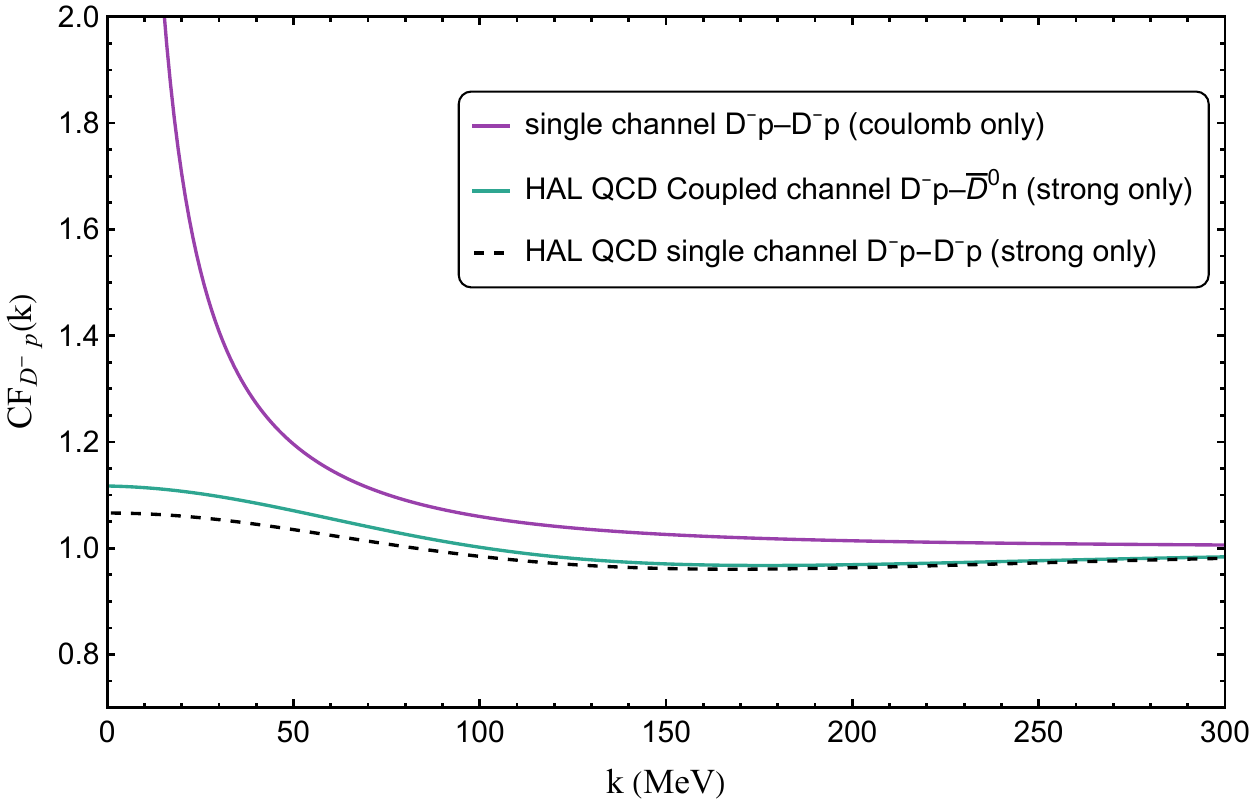} 
\caption{$D^-p$ CFs calculated with the Coulomb interaction alone and with the HAL QCD strong interaction alone. For the strong interaction, the green solid and black dashed curves show the coupled- and single-channel results, respectively.}
\label{coulomb1}
\end{figure}

Our analysis incorporates three key parts: the strong interaction from HAL QCD, the Coulomb interaction, and the coupled-channel effect. For the $D^{-} p$ system, the strong interaction mixes $I=0$ and $I=1$. When considering the coupled-channel effect, the total strong interaction is more attractive than in the single-channel case, as shown by the green solid line in Fig.~\ref{coulomb1}. In addition, the Coulomb interaction between $D^{-}$ and $p$ further enhances the overall attraction. The Coulomb interactions dominate at low momentum. As a result, the $D^{-} p$ CF is significantly enhanced at low relative momenta. In contrast, the $D^{+} p$ system is purely $I=1$ (isospin symmetry forbids mixing with $D^0 n$) and experiences Coulomb repulsion. Therefore, its CF reflects repulsive interactions.

\section{Summary and outlook}

Femtoscopy has provided more information about hadron-hadron interactions and the nature of exotic hadron states. In this work, we derived the $D^-p$ and $D^+p$ interactions in chiral effective field theory by fitting the LO and NLO LECs of the chiral $\bar DN$ interaction to the HAL QCD phase shifts. We calculated the corresponding CFs and compared the results with the $D^+p$ CF obtained with the $DN$ interaction of Ref.~\cite{Wang:2020dhf} and the $D^-p$ CF obtained with the HAL QCD $\bar DN$ interaction.  The HAL QCD result and our ChEFT results for $D^-p$ have similar momentum dependence and were compared with the ALICE data at $\sqrt{s}=13$ TeV. The coupling to $\bar D^0n$ gives a modest enhancement of the low-momentum $D^-p$ CF, and the Coulomb attraction dominates the enhancement near threshold. Future studies are needed to distinguish between these interaction models.

We stress that current experimental uncertainties prevent us from accurately determining the interactions and the nature of the related exotic hadrons. We look forward to more precise experimental data on CFs to help us refine our theoretical model, determine the low-energy constants of ChEFT and assess the existence of near-threshold bound states. Extension of the current study to the $D^* (\bar{D}^*) N$ system is under way.

\noindent {\it Acknowledgement.—}

This work is partly supported by the National Natural Science Foundation of China under Grants No. W2543006 and No.12435007 and the Fundamental and Interdisciplinary Disciplines Breakthrough Plan of the Ministry of Education of China-JYB2025XDXM204.
Zhi-Wei Liu acknowledges support from the National Natural Science Foundation of China under Grant No.12405133 and the Shenzhen Science and Technology Program under Grant No.ZDSYS20230626091501002. Jun-Xu Lu acknowledges support from the National Natural Science
Foundation of China under Grant No.12522505

\bibliography{reference}

\end{document}